\documentclass[runningheads]{llncs}

\usepackage[T1]{fontenc}
\usepackage{amssymb}
\usepackage{amsmath}
\usepackage{underscore} 
\usepackage[utf8]{inputenc}
\usepackage{listings}
\usepackage{cleveref}
\usepackage{dblfloatfix}

\usepackage{todonotes}
\usepackage{listings}
\usepackage[normalem]{ulem}

\newcommand{\corrstart}{}
\newcommand{\corrend}{}
\newcommand{\correction}[1]{\corrstart #1\corrend{}}

\newcommand{\FORGET}[1]{}

\lstdefinelanguage{hfc}{
	basicstyle=\ttfamily\small, 
	frame=none,
	basewidth=0.5em,
	sensitive=true,
	morestring=[b]",
	morecomment=[l]{//},
	morecomment=[n]{/*}{*/},
	commentstyle=\color{OliveGreen},
	keywordstyle=\color{blue}\textbf, keywords={def}, otherkeywords={=>,||,\&\&,!,<=,==},
	keywordstyle=[2]\color{red}\textbf, keywords=[2]{rep,nbr,nbrLocal,nbrRemote,if,else,share,let,in},
	keywordstyle=[3]\color{violet}, keywords=[3]{mux,dist,lag,dist,sumHood,countHood,allHood,anyHood,locHood,minHood,minHoodLoc,maxHood,max,foldHood,fst,snd,nbrDist,nbrLag},
	keywordstyle=[4]\color{orange}\textbf, keywords=[4]{somewhere,BIS,gossipEver,gossipMax},
	keywordstyle=[5]\color{blue}, keywords=[5]{false,true,infinity,null}
}

\newcommand{\BNFcce}{{\bf ::=}}
\newcommand{\BNFmid}{\,\bigr\rvert\,}

\newcommand{\anyvalue}{\mathtt{v}}

\newcommand{\neigh}{\rightsquigarrow}

\newcommand{\eventS}[0]{E}
\newcommand{\eventId}[0]{\epsilon}

\newcommand{\deviceId}[0]{\delta}

\newcommand{\formula}[0]{\phi}
\newcommand{\formulalt}[0]{\psi}
\newcommand{\prop}[0]{q}

\DeclareMathOperator{\DX}{\mathrm{Y}}
\DeclareMathOperator{\AX}{\mathrm{AY}}
\DeclareMathOperator{\EX}{\mathrm{EY}}
\DeclareMathOperator{\DU}{\mathrm{S}}
\DeclareMathOperator{\AU}{\mathrm{AS}}
\DeclareMathOperator{\EU}{\mathrm{ES}}
\DeclareMathOperator{\DF}{\mathrm{P}}
\DeclareMathOperator{\AF}{\mathrm{AP}}
\DeclareMathOperator{\EF}{\mathrm{EP}}
\DeclareMathOperator{\DG}{\mathrm{H}}
\DeclareMathOperator{\AG}{\mathrm{AH}}
\DeclareMathOperator{\EG}{\mathrm{EH}}

\DeclareMathOperator{\SI}{\Box} 
\DeclareMathOperator{\SC}{\Diamond} 
\DeclareMathOperator{\SB}{\partial} 
\DeclareMathOperator{\SBI}{\partial^-} 
\DeclareMathOperator{\SBC}{\partial^+} 
\DeclareMathOperator{\SR}{\mathcal{R}} 
\DeclareMathOperator{\ST}{\mathcal{T}} 
\DeclareMathOperator{\SU}{\mathcal{U}} 
\DeclareMathOperator{\SG}{\mathcal{G}} 
\DeclareMathOperator{\SF}{\mathcal{F}} 

\definecolor{dark-gray}{gray}{0}

\definecolor{mylightgray}{rgb}{0.97,0.97,0.97}
\definecolor{mygreen}{rgb}{0,0.6,0}
\definecolor{mygray}{rgb}{0.5,0.5,0.5}
\definecolor{mymauve}{rgb}{0.58,0,0.82}

\lstdefinelanguage{Protelis}{
    language=Java,
    morecomment=[l]{//},
    morecomment=[s]{/*}{*/},
    keywords={def, share, if, mux, else, let, in, import, self, public, rep, nbr}, 
    keywords=[2]{false, true, e, pi, infinity, NaN, area, sense,minHood,allHoodPlusSelf,anyHoodPlusSelf,nbrRange,sumHood}, 
    keywordstyle=[2]\color{blue},
    keywords=[3]{isRecentEvent,summarize,S,distanceTo,hopDistanceTo,bisGradient}, 
    keywordstyle=[3]\color{blue}\bfseries,
    keywords=[4]{interior,closure,somewhere,reaches,touches,surroundedBy,implies}, 
    keywordstyle=[4]\bfseries,
    keywords=[5]{densityEstimation,countNearby,crowdTracking,warning,dangerousDensity,gossipEver}, 
    keywordstyle=[5]\color{violet}\bfseries,
    keywords=[6]{env, DIAMETER, OVERCROWDED, AT\_RISK, NONE, PI}, 
    keywordstyle=[6]\color{orange}\bfseries,
    frame=no,
    breaklines=true,
    captionpos=b,
    keepspaces=true,
    backgroundcolor=\color{mylightgray},    
    basicstyle=\linespread{0.5}\ttfamily\small,
    keywordstyle=\bfseries\color{red},
    emphstyle={\bfseries\color{blue}},
    stringstyle=\ttfamily\color{purple},
    commentstyle=\ttfamily\color{mygreen}
}

\lstdefinelanguage{scala}{
  keywords={abstract,case,catch,class,def,%
    do,else,extends,false,final,finally,%
    for,if,implicit,import,match,mixin,%
    new,null,object,override,package,%
    private,protected,requires,return,sealed,%
    super,this,throw,trait,true,try,lazy,%
    type,val,var,while,with,yield,forSome},
  otherkeywords={=>,<-,<\%,<:,>:,\#,@},
  sensitive=true,
  morecomment=[l]{//},
  morecomment=[n]{/*}{*/},
  morestring=[b]",
  morestring=[b]',
  morestring=[b]"""
}

\usepackage{enumitem}
\setlist[itemize]{leftmargin=*, topsep=0pt}
\begin{document}

\title{Distributed Runtime Monitoring with Aggregate Computing on Mobile Devices}
\titlerunning{\strut}
\author{Volker Stolz\inst{1}\orcidID{0000-0002-1031-6936}
\and
Giorgio Audrito\inst{2}\orcidID{0000-0002-2319-0375}}

 \institute{Høgskulen på Vestlandet, Bergen, Norway \email{volker.stolz@hvl.no} \and Università degli Studi di Torino, Torino, Italy \email{giorgio.audrito@unito.it}}

\maketitle

\begin{abstract}
  Wearable devices give new opportunities to monitor the safety of human behaviour in critical situations.
  Strategies used for monitoring device swarms can be naturally ported to human monitoring, by running the monitors on wearable devices connected to their human owners.
  In most wearable architectures, a crucial role is played by a smartphone, which usually coordinates multiple wearables of a single owner.
  Thus, for the time being, the smartphone itself is the natural candidate for running such a monitor.
  Using the communication capabilities of the phone, we can implement distributed monitors, combining events from neighbouring devices.

  As implementation platform for distributed temporal and spatial monitors on a mobile phone, we choose an aggregate computing platform that uses broadcast-based, serverless communication through Bluetooth.
  We demonstrate a prototype of a distributed monitoring application of human behaviour in a critical situation (here: evacuation) on this platform.
  The application is deployed on (Android) smartphones, does not require an internet connection, and monitors distributed space-time properties expressed as logical formulas, which are translated into aggregate computing programs.
  The decentralised monitors are continuously updated and interact with the users through the smartphone application's user interface.
  A preliminary experiment illustrates potential uses of the approach in a small-scale real-world scenario.

\end{abstract}

\section{Distributed Runtime Verification}\label{sec:DistributedRuntimeVerification}

Runtime monitoring is a lightweight verification technique dealing with the observation of a system execution with respect to a specification \cite{DBLP:journals/jlp/LeuckerS09}.
Specifications are usually trace- or stream-based, with events mapped to atomic propositions in the underlying logic of the specification language.
Popular specification languages include regular expressions and the Linear Time Logic (LTL).
Distributed runtime monitoring comprises both monitoring of distributed systems, and using distributed systems for monitoring.
Distribution is particularly challenging for verification purposes, as it requires to deal with issues such as synchronisation, communication faults, lack of global time, and so on.

In this paper, we address the design of distributed and decentralised runtime monitors \cite{Francalanza2018}, assuming that every agent of the system executes independently, and occasionally synchronizes or communicates with other agents via a given communication platform. Following Francalanza et al's terminology, we model agents as \textit{processes} and consider any two processes as \textit{remote} to each other. Every process produces a \emph{local trace of events}, which is a sequence of sets of observable values derived from the agent's sensors or behaviour. Agents are allowed to appear or disappear from the system, thus different local traces are never aligned in time, i.e., events in the same position of each trace do not necessarily happen at the same time. Monitors check properties of the system by analysing their traces. We follow an \emph{online} evaluation strategy, where the monitors are executed together with the processes themselves, being hosted at the same location and communicating with neighbour monitors. We assume that every agent is executing the same monitor, and this allows us to connect with the traditional setup of runtime verification despite the distributed setting: from the perspective of a single monitor, a single trace is evaluated, although this trace may contain events from remote nodes.
Our approach is agnostic to \emph{failures}, which usually make distributed systems harder to manage:
a non-responsive node does not disrupt the distributed monitoring process, although it can still influence its verdict.
We do not explicitly address message corruption or faulty sensors.
\correction{We improve over previous works on distributed runtime verification \cite{DBLP:journals/jlp/FrancalanzaGP13} by proposing an automated synthesis of monitors from high-level specifications in a logic with modalities for both space and time.}

\section{Aggregate Computing}\label{sec:AggregateComputing}

Intensive research has revolved on the search for suitable programming abstractions for ensembles of devices \cite{SpatialIGI2013,Viroli-Et-al:COORDINATION-2018}.
Among those, \emph{aggregate computing} \cite{BPV-COMPUTER2015} has emerged as a generalisation of the previous approaches, aiming to define a programming model able to express complex distributed processes through function composition, with a semantics defined in terms of a gossip-like computational process, and supporting reusability of collective adaptive behaviour. Inspired by ``fields'' in physics, this aim is achieved through the notion of \emph{computational field}, defined as a global data structure mapping devices of the distributed system to computational values. Such fields can be computed from a set of input fields (e.g., from sensors) either at a low-level, through simple programming language constructs, or at a high-level by composition of general-purpose building blocks of reusable behaviour, and can be ultimately fed to actuators to realise a whole collective adaptive services.

The \emph{field calculus} \cite{avdpb:TOCLhfc} is a minimal but universal language for aggregate computations over distributed networks of mobile devices, each capable of asynchronously performing simple local computations, and of interacting with a neighbourhood by local exchanges of messages. The field calculus provides mechanisms to express and compose such distributed computations, on a level of abstraction that avoids the explicit management of message exchanges, device position and quantity, and so on. In this context, a single program is periodically and asynchronously executed on every device, according to a cyclic schedule:
\begin{enumerate}
    \item first, the device gathers contextual information from sensors, local memory, and recently collected messages; the latter in the form of a \emph{neighbouring value}, which is a map from neighbour devices $\deviceId$ to values $\anyvalue$;
    \item then, when a computation round starts, the device evaluates the program with the information just gathered as input;
    \item finally, the computation result is stored locally, broadcast to neighbours, and possibly fed to actuators \correction{(e.g.,~motors, robotic arms, user interfaces, etc.).}
\end{enumerate}

Through the repetitive execution of rounds as above, across space (where devices are located) and time (when devices start a new cycle), a global behaviour emerges~\cite{viroli:selfstabilisation}, which can be understood as occurring on the overall network of interconnected devices, modelled as a single \emph{aggregate machine} equipped with a neighbouring relation. A formal semantics is given to field calculus programs through the classical notion of \emph{event structure} \cite{lamport:events}, which is also used to interpret temporal logic formulas. An \emph{event structure} is a finite set of events $\eventS$ together with an acyclic \emph{neighbouring relation} $\neigh \subseteq \eventS \times \eventS$ modelling message passing. We say that a sequence of neighbour events $\eventId_1 \neigh \ldots \neigh \eventId_n$ is a \emph{message path}.

\begin{figure}[t]
	\centering
	\includegraphics[scale=1]{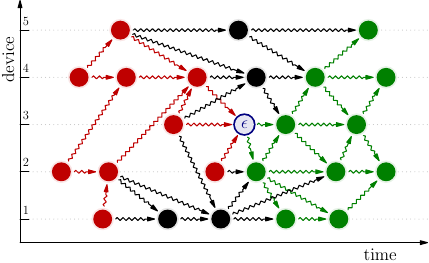}
	\vspace{-10pt}
	\caption{Sample event structure \cite{DBLP:journals/jss/AudritoDSTV22}, split in events $\eventId'$ in the causal past of $\eventId$ ($\eventId' < \eventId$, in red), events in the causal future ($\eventId < \eventId'$, in green) and concurrent (in black).} \label{fig:structure}
\end{figure}

Event neighbouring induces the \emph{causality relation} $< \subseteq \eventS \times \eventS$, defined as the transitive closure of $\neigh$ and modelling causal dependence. An example structure is shown in Figure~\ref{fig:structure}. In practice, event structures arise from device neighbourhood graphs changing over time. For instance, device $3$ in Figure~\ref{fig:structure} appears at a certain point in time, with devices 4 and 1 as neighbours, but after a few steps its neighbours become devices 2 and 4.
We refer the reader to \cite{DBLP:conf/fm/AudritoDSST26} for a high-level overview and use cases.

\section{Temporal and Spatial Logics}\label{sec:logics}

In order to express properties of systems distributed in space and time, both spatial (SLCS) and temporal (past-CTL) logics have been studied and shown to be naturally translatable into efficient field calculus monitors \cite{a:jss:spatial,DBLP:journals/jss/AudritoDSTV22}.

\setcounter{figure}{1}
\begin{figure}[!t]
\centering
\centerline{\framebox[\linewidth]{$
	\begin{array}{l@{\,}c@{\,}l@{\hspace{-2mm}}r}
	    \formula & \BNFcce & \bot \BNFmid \top \BNFmid \prop \BNFmid (\neg \formula) \BNFmid (\formula \!\wedge\! \formula) \BNFmid (\formula \!\vee\! \formula) \BNFmid (\formula \!\Rightarrow\! \formula) \BNFmid (\formula \!\Leftrightarrow\! \formula)
	    & {\footnotesize \mbox{logical}}
		\\[3pt]
		& & \BNFmid (\DF \formula) \BNFmid (\AF \formula) \BNFmid (\EF \formula) \BNFmid (\DG \formula) \BNFmid (\AG \formula) \BNFmid (\EG \formula)
		& {\footnotesize \mbox{temporal}}
		\\[3pt]
		& & \BNFmid (\DX \formula) \BNFmid (\AX \formula) \BNFmid (\EX \formula) \BNFmid (\formula \DU \formula) \BNFmid (\formula \AU \formula) \BNFmid (\formula \EU \formula)
		\\[3pt]
		& & \BNFmid (\SI \formula) \BNFmid (\SC \formula) \BNFmid (\SB \formula) \BNFmid (\SBI \formula) \BNFmid (\SBC \formula)
		& {\footnotesize \mbox{spatial}}
		\\[3pt]
		& & \BNFmid (\formula \SR \formula) \BNFmid (\formula \ST \formula) \BNFmid (\formula \SU \formula) \BNFmid (\SG \formula) \BNFmid (\SF \formula) \\[3pt]
	\end{array}
$}
}
\caption{Syntax of past-CTL and SLCS.} \label{fig:syntax}
\end{figure}

Figure \ref{fig:syntax} presents the syntax of the past-CTL and SLCS logics. They are based on atomic propositions $\prop$ representing observables, share usual logical operators, and enrich them with either temporal or spatial modalities. The temporal modalities are almost identical to those in traditional CTL, with two main differences:
\begin{itemize}
	\item temporal operators are interpreted in the past (and thus their names are changed accordingly), along \emph{message paths} that all happened (and are not alternative realities); \correction{this ensures that formulas have a definite truth value computable at runtime;}
	\item there are un-quantified versions of the operators along with quantified versions, which refer to the linear past on a same device (and thus behave as past-LTL operators).
\end{itemize}
Past-CTL formulas can be interpreted in event structures (Fig.~\ref{fig:structure}), giving a truth value for each event. The modalities take inspiration from the words \emph{Yesterday}, \emph{Since}, \emph{Previously}, \emph{Historically}. We choose $\DX, \EX, \DU, \AU, \EU$ as primitive, with the following informal meaning:
\begin{itemize}
	\item $\DX\formula$ means ``$\formula$ held in the previous event on the same device'';
	\item $\EX\formula$ means ``$\formula$ held in some previous event on any device'';
	\item $\formula\DU\formulalt$ means ``$\formulalt$ held in some past event on the same device, and $\formula$ has held on the same device since then'';
	\item similarly, $\formula\AU\formulalt$ (resp.~$\formula\EU\formulalt$) mean ``for all paths (resp.~exists a path) of messages reaching the current event, $\formulalt$ held in some event of the path and $\formula$ has held since then''.
\end{itemize}
The other operators can be derived from them by usual means, through $\AX \formula \triangleq \neg \EX \neg \formula$; $\DF \formula \triangleq \top \DU \formula$ (similarly for $\AF$, $\EF$ with $\AU$, $\EU$); $\DG \formula \triangleq \neg \DF \neg \formula$ (similarly for $\AG$, $\EG$ with $\EF$, $\AF$).

The spatial modalities are those of SLCS \cite{a:jss:spatial,loreti:spatial:logic}, and can be divided into \emph{local} and \emph{global} modalities. 
The local modalities are:
\begin{itemize}
	\item $\SI \formula$ (interior): true at points where all neighbours satisfy $\formula$;
	\item $\SC \formula$ (closure): true at points where a neighbour satisfies $\formula$;
	\item $\SB$, $\SBI$ and $\SBC$ represent respectively \emph{boundary} (closure without interior), \emph{interior boundary} \correction{(set without the interior)} and \emph{closure boundary} \correction{(closure without the set).}
\end{itemize}
The global modalities are:
\begin{itemize}
	\item $\formula \SR \formulalt$ (reaches): true at the ending points of paths in the graph whose starting point satisfies $\formulalt$, and where $\formula$ holds on each point on the path;
	\item $\formula \ST \formulalt$ (touches): true at the end of paths whose start satisfies $\formulalt$ and where $\formula$ holds in the rest of the path;
	\item $\formula \SU \formulalt$ (surrounded by): true at points in an area satisfying $\formula$, whose closure boundary satisfies $\formulalt$;
	\item $\SG \formula, \SF \formula$ (everywhere, somewhere): true where $\formula$ holds in every (resp.~some) point of every (resp.~some) incoming path.
\end{itemize}
Note the potential for confusion between the last two spatial operators with the more common temporal operators $G/F$ for \emph{always/eventually} in e.g.\ LTL.

\section{Monitoring Human Behaviour}\label{sec:experiment}

As a paradigmatic example of runtime monitoring of human behaviour, we considered an evacuation scenario. Assume that an emergency alarm is issued, and the evacuation of a building starts. In order to improve the efficiency of the evacuation, an assistant app may give directions to people, splitting them into groups going in different directions, in order to use all available exit routes thus maximising the flow of people.

In order to promote users to follow the app advice, an automated monitor may check whether a user is complying to the given directions or not. A prototype approach for achieving this result is checking whether a user eventually becomes part of an ``homogeneous'' group of people, all going towards the same exit. Consider the following propositional variables:
\begin{itemize}
    \item $ED$ is true if the evacuation process should now be done (finished);
    \item $L$ is true if the user is part of the ``left'' group, false if it is part of the ``right'' group.
\end{itemize}
Using spatial and temporal logic, we can build the following formulas to monitor.
\begin{itemize}
    \item $\formula_{HG} = (L \Rightarrow \SG L) \wedge (\neg L \Rightarrow \SG \neg L)$, checks whether the user is part of an \emph{homogeneous group}: if the user is part of the left group, then everyone in its connected area should also be in the left group; and similarly for the right group.
    \item $\formula_{TF} = \AG (ED \Rightarrow \formula_H)$, checks whether we are \emph{free of traitors} who are ignoring the directions:
      it has always and everywhere been the case that after the evacuation is done everyone is within an homogeneous group.
      The purpose of this observable is to control in the experiment that participants where following instructions and as demonstration of additional spatio-temporal operators.
\end{itemize}
By monitoring these formulas, the evacuation app could possibly give real-time advice to users, although in a critical safety scenario it may not always be effective or beneficial. More realistically, the data gathered could be used in training or after the end of the emergency by security planners, giving them hints guiding their effort into improving the evacuation plans and assistants.

\subsection{AC on Android}

\begin{figure}[tbph]
  \centering
  \includegraphics[scale=0.15]{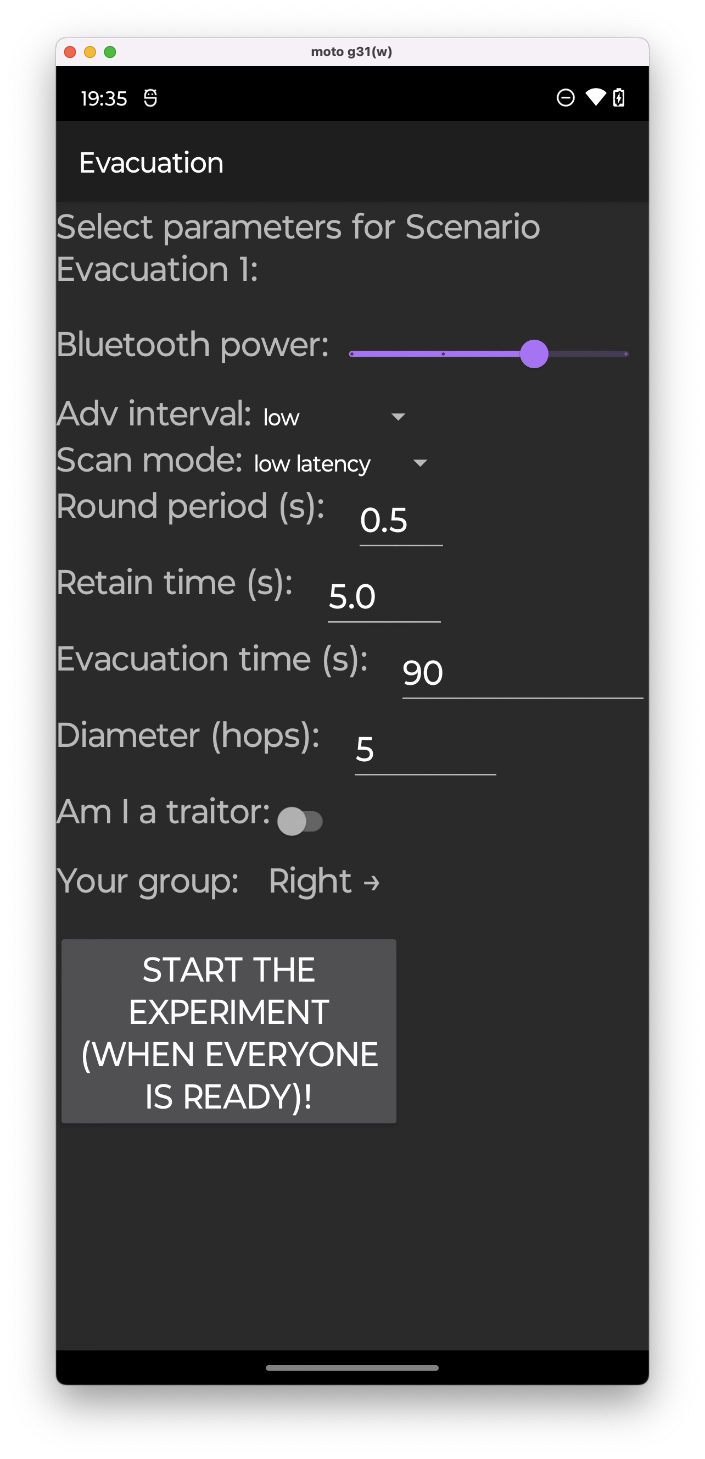}
  \quad
  \includegraphics[scale=0.15]{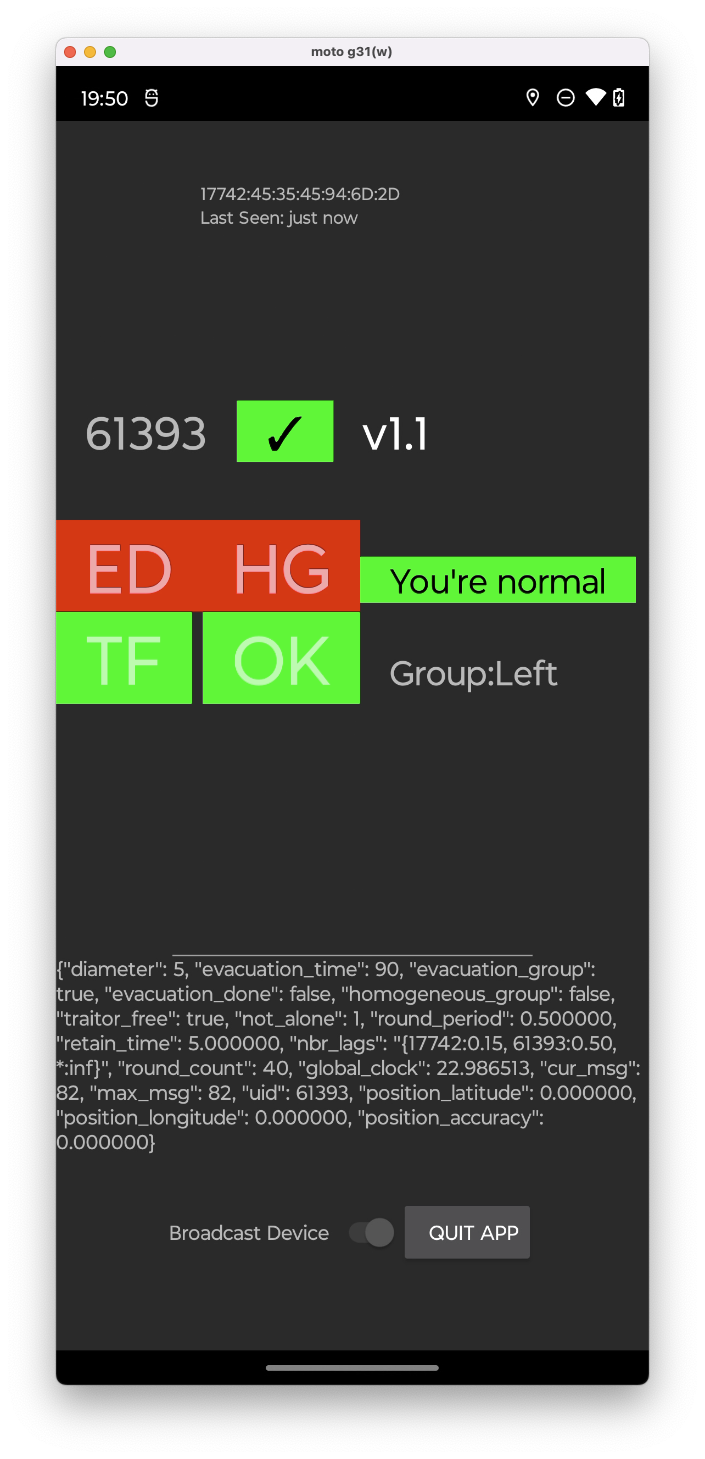}
  \caption{User interface of the \emph{Evacuation} app}
  \label{fig:app}
\end{figure}

In order to practically implement a distributed monitor as in the scenario described before, given that space-time formulas are naturally monitored in AC, we included the FCPP-library (C++, see \url{https://fcpp.github.io}) for building AC applications as part of an Android project.
The library is self-contained as it runs the main loop of an FCPP-program in a separate thread, and only requires a broadcast interface to emit/receive binary communication packets, as well as an API to implement setters and getters for communicating values between the Java UI (User Interface) and the FCPP-program.
The library is compiled together with the FCPP-program (here consisting of the two formulas at the top-level) using the Android Native Development Kit (NDK).
Through the help of the Java Native Interface (JNI),
the FCPP-program can both call the Android application code, as well as can be called from the Android code.%
\footnote{The source code for both the Android app and the FCPP library are freely available at \url{https://github.com/fcpp/androidDemoApp}.}
The formulas can be elegantly formulated through C++ templates, resulting e.g.\ in:
\lstinline[language=C++]!node.storage(traitor_free{}) = AH(CALL, ed <= hg);!

The UI of our application is shown in Figure~\ref{fig:app}, and consists of two parts composed through Android fragments. The initial dialog (on the left) sets communication parameters for the Bluetooth stack and parameters of the particular experiment.
The most relevant ones are: the \emph{Bluetooth power} level (trading longer range for higher power consumption); the \emph{scan mode} (checking for incoming data more frequently at the cost of higher power consumption); the \emph{round period} setting how frequently FCPP should run computational rounds; and the \emph{retain time} after which received messages are discarded by FCPP.
The experiment-specific part includes: an upper bound on the expected \emph{diameter} of the network in hops; whether the user should be a \emph{traitor}, not following advices; which \emph{group} has been (randomly) assigned to the user on startup.

Once the experiment is started, the application creates the FCPP-thread (passing on startup parameters, e.g., the assigned group), and Android and FCPP interact in the following way. On the one hand, event-handlers periodically obtain sensor values (currently, only the position via GPS) and pass them through setters into FCPP.
Through a call-back, FCPP periodically polls a buffer for new packets.
This buffer is filled through Android's callbacks when a Bluetooth broadcast has been received from another device.
Likewise, outgoing packets are passed to the Android application and polled and advertised by the Bluetooth stack from a thread in the app.
The UI periodically calls the FCPP-getters for the current values (such as ``evacuation done'') and updates the graphical elements.

For the evacuation scenario, the central part of the UI shows the following data: whether the \emph{evacuation} should now be \emph{done} (ED), whether this phone is a part of an \emph{homogeneous group} (HG), and whether this group is \emph{traitor-free} (TF). The OK flag reports true (green) when at least a neighbour has been detected, as a sanity-check for the Bluetooth communication stack.
The right-most two elements just repeat local information, whether this device was configured as a traitor and its evacuation group in the setup.
More detailed information is included in the bottom and top part of the UI, mostly for debugging and data mining purposes.
\setlength{\abovecaptionskip}{-5pt}

\subsection{Experiment Results}

We conducted an experiment with eight students (BSc, MSc, PhD) that had compatible Android phones to collect initial results about the feasibility of our approach both in terms of the implemented solution, and the overall usability.
This does not only include the technical aspects, but also to collect experience with conducting an experiment which relies primarily on human participation: configuring the app for a particular experiment, synchronizing the start, and moving with the phone through physical space.
In addition to observing the expected changes in the phone UI, we also logged all data on a server for retrospective analysis.

\setlength{\abovecaptionskip}{0pt}
\begin{figure}[tbph]
  \centering
  \includegraphics[scale=0.1725]{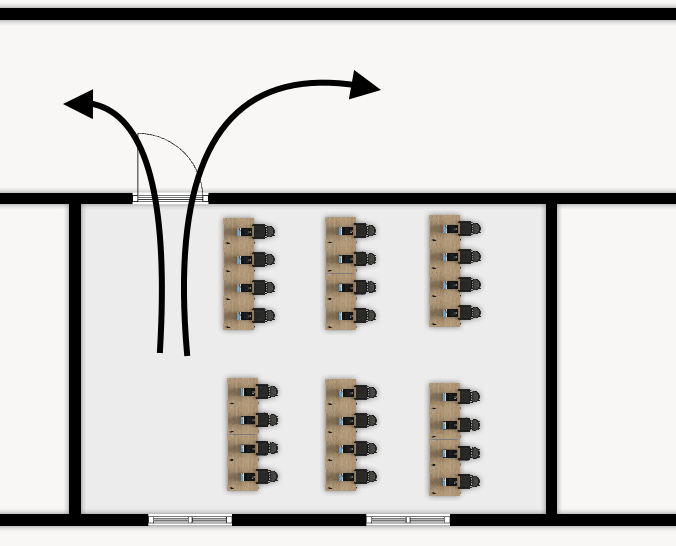}
  \caption{Experiment (not to scale)}
  \label{fig:room}
\end{figure}
The Evacuation experiment was conducted in a seminar room with room for ca.\ 20 people.
This should guarantee that all phones would be able to communicate directly with each other initially.
After explaining the flow of the experiment, we confirmed the configuration of the app with the students.
We ran the experiment three times: as a baseline without any ``traitor'' (to just observe the expected network-partitioning), and then twice with a single traitor.
After giving the start-signal, students hit the ``Start the Experiment'' button, and we confirmed the correct initial status of each application
(ED: false, HG: false, TF: true, OK: true).
According to their group-assignment (left/right/traitor), students exit the room (see Figure \ref{fig:room} for an illustration).
As the room was situated in the middle of a corridor, each group walked down the corridor according to their direction,
including walking around a corner at the end of the corridor in the case of the left group,
and walking into a stairwell in the case of the right group.
Observation confirmed that the networks partitioned as expected,
and derived values converged onto their expected values within a few seconds.

\paragraph{Technical challenges.} We did not record the exact phone types and Android OS versions of our participants.
The experiment showed quite some variability in behaviour that we attribute to the Bluetooth-stack:
with identical communication settings, a particular phone would repeatedly stop reporting its neighbours for a few seconds,
yet correctly broadcast its presence, leading to flaky intermittent state-changes on that phone.

\section{Conclusion}

In this paper, we start investigating on the usage of runtime monitoring techniques to track human behaviour, running monitors on smartphones that gather relevant data from wearable sensors.
The usage of runtime monitoring in this setting seems particularly appropriate, as human behaviour cannot be statically assessed a-priori: although simulations of human behaviour may provide useful insights, a runtime control is necessary.
In aggregate computing, each device executes the same computation and exchanges data with neighbours, here computing its verdict on the different properties.

We then devised a simplified evacuation scenario, implementing it as an Android mobile phone application integrated with the FCPP framework for aggregate computing.
This approach was evaluated as to its technical feasibility in a limited real-world experiment involving eight university students.

The code developed includes parts (libraries and their integration) that can be easily reused for more complex monitors. The monitor code itself is already reusable between the FCPP framework (including its graphical simulator) and the Android application: the code implementing the monitored formulas can be directly included into a simulation project.
As future work, the visualization framework of the simulator could be easily extended to also replay traces recorded in experiments.
Our long-term goal is to provide an IDE that allows seamless management of prototyping AC programs and their parameters and properties through multiple simulations, and then exporting it for deployment as a mobile application for both Android and iOS, which would allow for further scenarios and experiments.
This will also allow us to address a non-computer science audience such as civil engineers who might have relevant application areas for distributed monitoring through wearables.

\vspace*{-2mm}
\bibliographystyle{splncs04}
\bibliography{long}

\end{document}